\documentclass[10pt,a4paper,twocolumn]{article}

\usepackage[textwidth=508bp,textheight=680bp,centering]{geometry}
\usepackage{amsmath,amssymb}
\usepackage{cite}
\usepackage{placeins}
\usepackage{graphicx}
\usepackage{booktabs}
\usepackage{microtype}
\usepackage[font=small,labelsep=period]{caption}
\usepackage[hyperfootnotes=false]{hyperref}

\makeatletter
\renewcommand\section{\@startsection{section}{1}{\z@}%
  {-2.6ex plus -0.7ex minus -.2ex}{1.2ex plus .2ex}%
  {\normalfont\normalsize\bfseries\centering}}
\renewcommand\subsection{\@startsection{subsection}{2}{\z@}%
  {-2.2ex plus -.5ex minus -.2ex}{1ex plus .2ex}%
  {\normalfont\normalsize\bfseries\centering}}
\makeatother

\title{Testing quantum mechanics with single photons in integrated photonic circuits}
\author{Josef Hlou\v{s}ek\textsuperscript{\ensuremath{\dagger},*},
Yigit Erarslan\textsuperscript{\ensuremath{\dagger},*},
Julian Gasteiger, Tommaso~Faleo, Sebastian Gstir, Gregor Weihs, and Robert Keil}
\date{\today}
\hypersetup{
  pdftitle={Testing quantum mechanics with single photons in integrated photonic circuits},
  pdfauthor={Josef Hloušek, Yigit Erarslan, Julian Gasteiger, Tommaso Faleo, Sebastian Gstir, Gregor Weihs, Robert Keil},
  hidelinks
}

\makeatletter
\newcommand{\compacttitle}{%
  \begin{center}
    {\large\bfseries \@title\par}
    \vspace{0.7em}
    {\normalsize \@author\par}
    \vspace{0.35em}
    {\small\itshape Institut für Experimental Physik, Universität Innsbruck,
      Technikerstr. 25, 6020 Innsbruck, Austria\par}
    \vspace{0.55em}
    {\small (Dated: \@date)\par}
  \end{center}%
}
\makeatother

\renewenvironment{abstract}
  {\begin{list}{}{\setlength{\leftmargin}{54bp}%
     \setlength{\rightmargin}{54bp}}\item\relax\small}
  {\end{list}}

\begin{document}
\twocolumn[{%
\compacttitle
\vspace{-0.4em}
\begin{abstract}
The fundamental postulates and mathematical formalism of quantum mechanics determine which phenomena the theory can describe and predict, yet their validity must ultimately be assessed experimentally.
Here, we directly test two foundational assumptions, the complex-number structure of quantum theory and Born’s rule, through the three-path Peres and Sorkin tests, respectively.
The ability of such tests to place stringent constraints on possible violations depends critically on suppressing systematic imperfections that can mimic genuine deviations, which remains a central challenge in current experiments.
To meet this requirement, we designed and characterized a fully integrated, reconfigurable three-path waveguide interferometer for joint single-photon Peres and Sorkin tests.
Using heralded single photons, we report the first interferometric realization of the three-path Peres test in the quantum regime and achieve the highest accuracy reported to date.
We quantify dominant error sources affecting both tests and establish a route toward integrated multipath interferometers capable of pushing both tests to higher levels of precision within a single experiment.
\end{abstract}
\vspace{0.5em}
}]
\begingroup
\renewcommand{\thefootnote}{\ensuremath{\dagger}}
\footnotetext[2]{These authors contributed equally to this work.}
\renewcommand{\thefootnote}{*}
\footnotetext[1]{\raggedright Corresponding authors:
\href{mailto:josef.hlousek@uibk.ac.at}{josef.hlousek@uibk.ac.at},
\href{mailto:yigit.erarslan@uibk.ac.at}{yigit.erarslan@uibk.ac.at}}
\endgroup

\begin{figure*}[!t]
    \centering
    \includegraphics[width=1\linewidth]{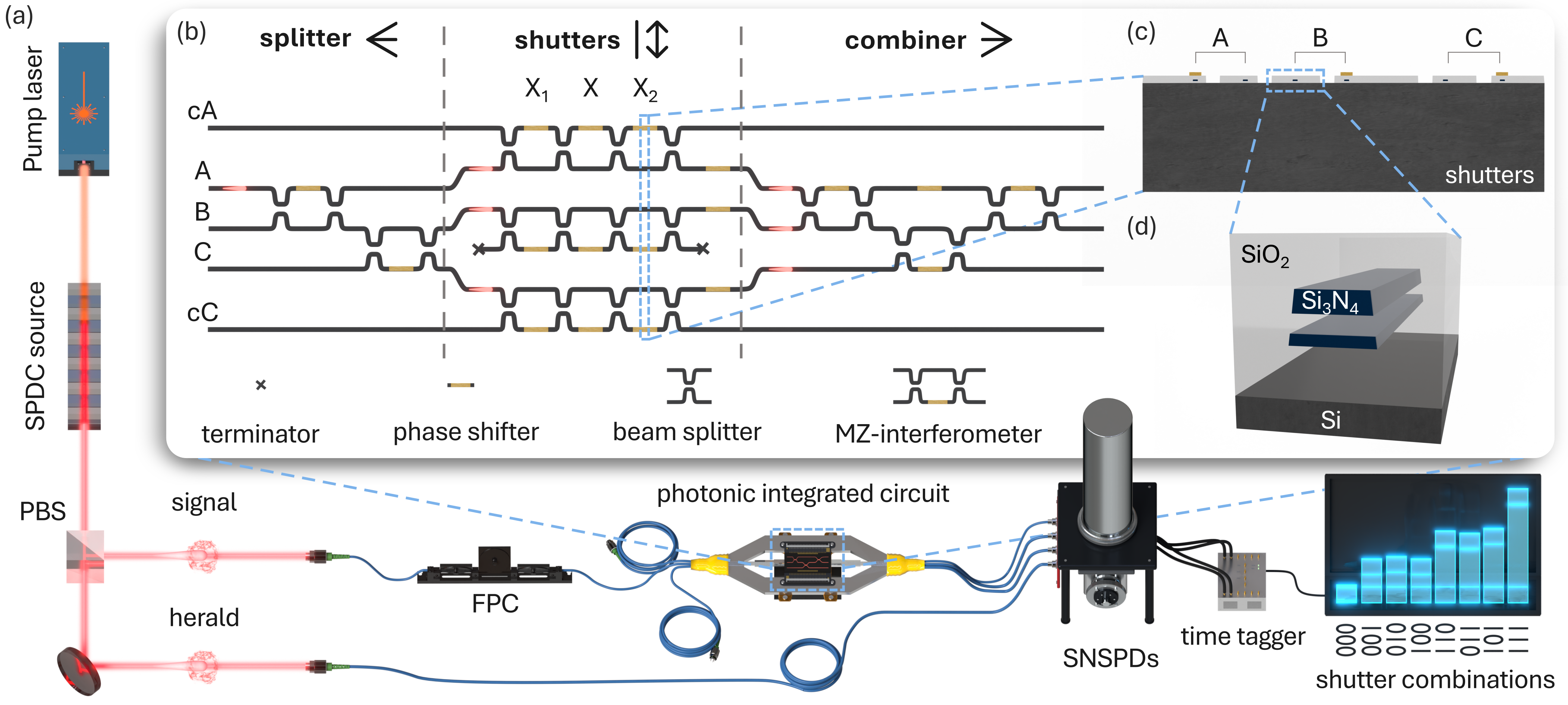}
    \caption{\textbf{Experimental setup.}
(a) 
Down-converted photon pairs are separated at a polarizing beam splitter (PBS) and collected into single-mode fibers.
A fiber polarization controller (FPC) aligns the polarization of signal photons to that of the polarization-maintaining fiber array used to couple light into the three-path waveguide interferometer.
The herald photon and the signal photon exiting from any of the three interferometer output ports of the chip are detected via superconducting nanowire single-photon detectors (SNSPDs), and a time-tagging unit records both single counts and coincidence events (heralded single counts).  
(b) Integrated interferometer architecture comprising a programmable three-mode splitter, three integrated shutters, and the output combiner. Auxiliary paths $\mathrm{cA}$ and $\mathrm{cC}$ are used for circuit calibration and characterization.
(c) Shutter-region layout with separated paths and thermal-isolation trenches.
(d) Schematic cross-section of the double-stripe TriPleX waveguide geometry. The silicon substrate is shown in grey, the silicon-dioxide cladding in light grey, and the two asymmetric silicon-nitride stripes in dark blue.}
    \label{fig_1}
\end{figure*}

\section{\label{sec_Introduction} Introduction}
Although the foundations of quantum mechanics were established in the 1920s \cite{Heisenberg1925, Schrdinger1926}, it was not until several decades later that dedicated experimental frameworks emerged to test axioms underlying quantum interference \cite{Peres1979, Sorkin1994}.
Such tests directly connect the mathematical structure of quantum theory to experimentally accessible observables and, thereby, provide a means of challenging individual postulates and constraining possible alternative formulations \cite{Jordan1934, Birkhoff1936, Stueckelberg1960, Adler1995, Leo1996, Zyczkowski2008, McKague2009, Dakic2014, Lee2016}.
The absence of observed violations from the outcome predicted by the postulates of quantum mechanics does not establish the universal validity of these postulates, but rather constrains possible deviations within the regimes and precision intervals explored so far.
The strength of these constraints depends on 
the statistical error and systematic uncertainties of the experiment.
Recent advances in experimental control now make it possible to revisit foundational questions of quantum theory with substantially improved precision and a more detailed understanding of systematic effects. 
This progress has enabled increasingly precise tests of hypercomplex quantum mechanics \cite{Kaiser1984, Procopio2017, Gstir2021, Sadana2022, Conlon2024}
in the so-called Peres test \cite{Peres1979} and searches for higher-order interference \cite{Sinha2010, Park2012, Jin2017, Kauten2017, Cotter2017, Barnea2018,Vogl2021}  
via the Sorkin test \cite{Sorkin1994}.
In the single-photon regime, 
these tests
independently and directly probe distinct structural assumptions of quantum theory through multipath quantum interference, without invoking a semiclassical description.

Peres proposed two variants of an experiment testing for possible deviations from standard complex quantum mechanics toward hypercomplex, particularly quaternionic, formulations \cite{Peres1979, Adler1995}.
Of the two variants, the simpler version tests whether phase operations commute. 
In quaternionic quantum mechanics, such operations do not generally commute, and the order in which two phase operations are applied can, in principle, become observable.
This version was first realized with neutron interferometry 
\cite{Kaiser1984} 
and later with heralded single photons 
\cite{Procopio2017}, yielding no evidence for non-commuting phases within experimental precision.
The more general interferometric realization of the Peres test measures all pairwise interferences over three coherent paths and 
aggregates these into a single parameter (\lq Peres parameter\rq) which equals unity for complex amplitudes with consistent relative phases \cite{Peres1979}. 
The stringent phase-stability requirements imposed by a three-path Peres test make integrated photonic interferometers the natural platform for a controlled implementation.
This scheme was first realized and characterized using coherent light in a reconfigurable waveguide interferometer with mechanical shutters \cite{Gstir2021}.
More recently, modified Peres-type tests have been implemented on a superconducting quantum processor using a gate-based encoding of the three-path Hilbert space \cite{Sadana2022} and, optically, using three separate coherent states with homodyne detection \cite{Conlon2024}.
While the latter coherent-state protocol achieves very high precision, its interpretation relies on additional assumptions in mapping the homodyne observables onto the probabilities entering the Peres test.

The Sorkin test probes Born’s rule \cite{Born1926} by examining whether quantum interference is fully described by pairwise contributions, as predicted by standard quantum mechanics \cite{Sorkin1994}.
The detection probabilities for all combinations of open and blocked paths in a three-path interferometer are aggregated into a single parameter (\lq Sorkin parameter\rq), which vanishes if only pairwise interference is present.
A nonzero value would, therefore, signal third-order interference beyond the conventional framework and could support generalized theories allowing such higher-order interference \cite{Zyczkowski2008, Dakic2014, Lee2016}. The first experimental test was performed via three-slit diffraction of attenuated classical light and heralded single photons \cite{Sinha2010}. More stringent bounds were later obtained with single photons in
multipath interferometers
\cite{Kauten2017,Vogl2021}. 
Tests of higher-order interference have also been implemented in several other physical platforms, including nuclear magnetic resonance spin ensembles \cite{Park2012}, single spins in nitrogen vacancy centres \cite{Jin2017} and diffraction of coherent matter waves \cite{Cotter2017,Barnea2018}. 
To date, all measurements remain consistent with vanishing higher-order interference and, therefore, with Born’s rule.

Here, we jointly perform single-photon three-path Peres and Sorkin tests on a fully integrated and reconfigurable 
waveguide interferometer.
Both tests require measurements across different combinations of open and closed paths, making independent control of the transmission in each interferometer arm essential. 
To satisfy this requirement while suppressing systematic effects, we designed a custom photonic-circuit architecture providing independent manipulation of the transmission and phase of all three paths. We observe small but statistically significant deviations from the outcomes predicted by conventional quantum mechanics.
We quantify the dominant experimental imperfections and assess their contributions to the observed deviations, thereby identifying the technical limitations that need to be addressed to achieve more accurate experiments.
Our results establish a new benchmark for experimental tests of the complex structure of quantum amplitudes and demonstrate the potential of integrated multipath interferometers for precision tests of quantum theory.

\section{Experimental setup}
We implement the Peres and Sorkin tests using the experimental setup shown in Fig.~\ref{fig_1}(a), centered on a fully integrated three-path interferometer featuring a custom photonic-circuit design (Fig.~\ref{fig_1}(b)).
Heralded single photons are generated via a type-II spontaneous parametric down-conversion (SPDC) source based on a custom apodized KTP crystal. The photon source is described in detail in Ref.~\cite{Faleo2026}. Continuous-wave pumping at $775\,\mathrm{nm}$ drives photon-pair generation at $1550\,\mathrm{nm}$.
One photon of the pair is directly detected as a herald, while the signal is coupled into the three-path waveguide interferometer with its polarization aligned to the chip's TE axis, facilitated by on-chip tapers for spot-size conversion.

The photonic chip is based on the low-loss TriPleX silicon-nitride platform \cite{Roeloffzen2018} and implements a fully integrated, reconfigurable three-path interferometer comprising an input splitter, three independently controlled path shutters, and an output combiner (Fig.~\ref{fig_1}(b)). The input single-photon state is distributed among the three interferometric arms A, B and C by a three-mode splitter synthesized from two Mach–Zehnder interferometers (MZIs). Each of these arms contains an integrated shutter that independently controls its transmission. The shutters are implemented as cascaded MZI-based switching elements \cite{Miller2015}, which provide high contrast between the open and closed states even for unbalanced splitting ratios at the beam splitters, realized here as directional couplers. Optical phases are controlled by integrated thermo-optic phase shifters (TOPSs), implemented as resistive chromium heaters positioned above the waveguides. Each shutter $X \in \{\mathrm{A,B,C}\}$ incorporates three TOPSs: the two outer TOPSs ($X_1$ and $X_2$) tune the effective splitting ratios of the input and output MZIs 
while the central TOPS ($X$) sets the internal relative phase and, thereby, switches the shutter between high-transmission and high-extinction configurations. In the high-transmission configuration (``open'' state of the shutter), the photons are routed towards the output combiner. In the opposite high-extinction case (``closed'' shutter), the photons are routed into the outer auxiliary paths (for paths A and C) or absorbed at a metallic terminator (path B). 
To reduce thermal cross-talk, the relevant waveguides are separated by at least $250\,\mu\mathrm{m}$ and by $30\,\mu\mathrm{m}$-wide trenches etched through the $\mathrm{SiO_2}$ cladding down to the substrate, as illustrated in Fig.~\ref{fig_1}(c). The individual waveguides employ the asymmetric double-stripe TriPleX structure consisting of two silicon nitride ($\mathrm{Si_3N_4}$) stripes embedded in silicon-dioxide ($\mathrm{SiO_2}$) cladding on a silicon substrate (Figure~\ref{fig_1}(d)).
Finally, the three paths are coherently recombined in a programmable three-mode output interferometer (combiner) based on the Reck decomposition \cite{Reck1994}.
The resulting control over path transmission, phase, and recombination enables repeated data acquisition for the shutter configurations required for both tests.
Photons from the three interferometer outputs and the herald arm were detected by superconducting nanowire single-photon detectors (SNSPDs), with heralded events identified from coincidences recorded by a time tagger.

\section{Results}
The chip architecture enables both the Peres and Sorkin tests to be performed using a common measurement protocol.
Each measurement cycle comprised all eight shutter configurations acquired sequentially in an independently randomised order to reduce correlations with slow drifts in optical power and the phases of the interferometer. 
To guide the choice of acquisition duration, we characterised the stability of the coincidence count rate normalised by the singles count rate using Allan deviation analysis.
In the acquisition-duration range from $200\,\mathrm{s}$ to $500\,\mathrm{s}$, the relative Allan deviation remained near its minimum at approximately $(3\text{--}4)\times10^{-4}$, following an initial decrease consistent with the averaging down of statistical fluctuations. Based on this analysis, data were collected for each shutter configuration until $1.5\times10^{7}$ heralding single counts had been recorded, corresponding to an acquisition duration of approximately $200\,\mathrm{s}$.
After each change of shutter configuration, a settling time of $2\,\mathrm{s}$ is necessary to ensure sufficient thermal stabilisation of the interferometer before data acquisition.
The full measurement cycle has been repeated 200 times to accumulate sufficient statistics. 
We simultaneously recorded photon counts at all three interferometer outputs, A, B, and C, where the amplitudes propagating through the shutters recombine at three
distinct points in phase space.
Overall, the entire measurement took approximately 90 hours.
The resulting test parameters are presented below, with statistical uncertainties expressed as standard errors of the mean corrected for autocorrelation in the measurement series \cite{Swanson2010}. For more details on the statistical analysis, we refer to Appendix~\ref{App:estimators}. The associated systematic biases are analysed in Section~\ref{Experimental Systematics}.

\subsection{Peres test}
\begin{figure}[!t]
    \centering
    \includegraphics[width=1\linewidth]{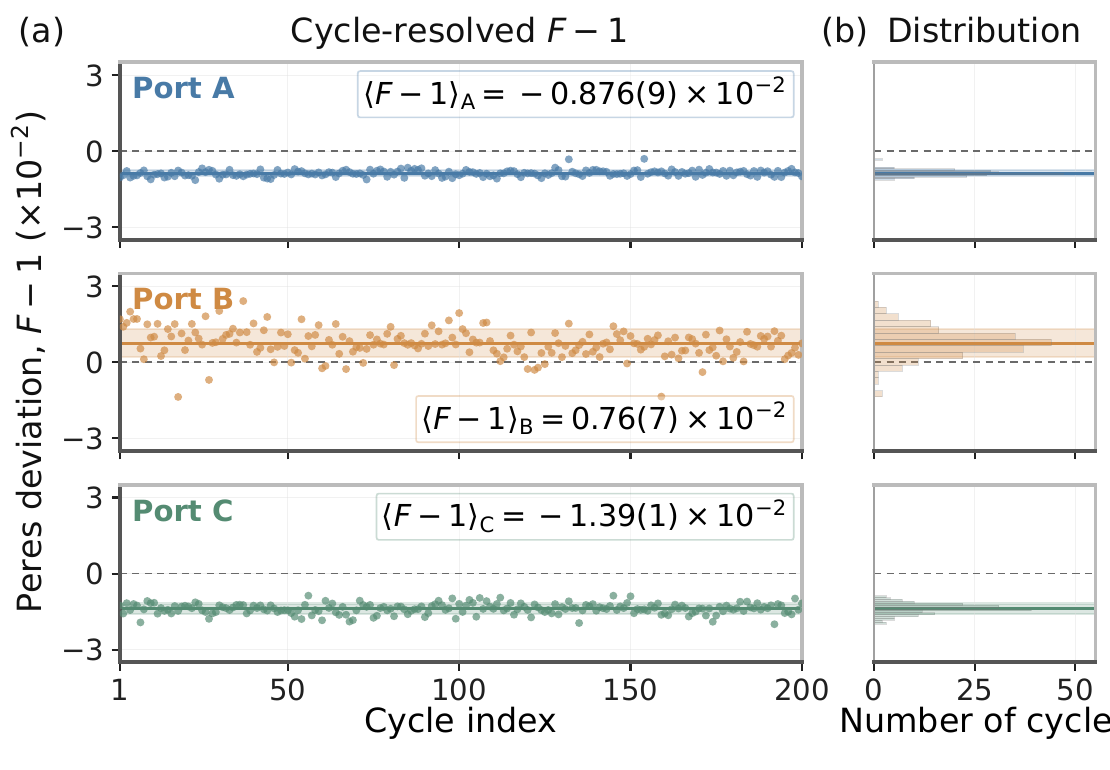}
\caption{
\textbf{Cycle-resolved Peres test (raw results).}
Cycle-by-cycle values of the Peres deviation $F-1$ for outputs A--C, with the corresponding distributions shown on the right. Solid lines indicate the cycle mean, shaded bands one standard deviation, and dashed lines the reference value $F-1=0$.}
    \label{fig_Peres}
\end{figure}

The Peres parameter $F$ is 
obtained from seven of the eight shutter configurations (all except the one with all three paths open), which determine the relative phases between paths A, B, and C \cite{Gstir2021}:
\begin{equation}
\begin{aligned}
    F &= \cos^{2}(\Delta\phi_{\text{BC}}) + \cos^{2}(\Delta\phi_{\text{CA}}) + \cos^{2}(\Delta\phi_{\text{AB}})\\
    & \quad-2\cos(\Delta\phi_{\text{BC}})\cos(\Delta\phi_{\text{CA}})\cos(\Delta\phi_{\text{AB}}),
\end{aligned}
\end{equation}
where
\begin{equation}
\label{eq:peres_cosine}
    \cos(\Delta\phi_{XY})
    =
    \frac{R_{XY}+R_0-R_X-R_Y}
    {2\sqrt{(R_X-R_0)(R_Y-R_0)}}.
\end{equation}
Here, $X,Y\in\{\mathrm{A},\mathrm{B},\mathrm{C}\}$, with $X\neq Y$, label the shutters in the corresponding paths. $R_X$ denotes the heralded coincidence counts at
a given interferometer output with only shutter $X$ open, $R_{XY}$ the counts with only shutters $X$ and $Y$ open, and $R_0$ the background counts with all shutters closed. Rather than the Peres parameter $F$, we report the deviation $F-1$, where $F-1=0$ corresponds to standard complex quantum mechanics (where the three phase differences $\Delta\phi_{\text{BC}}$, $\Delta\phi_{\text{CA}}$, $\Delta\phi_{\text{AB}}$ residing in the complex plane must naturally add to zero), while ${F}-1<0$ is compatible with hypercomplex extensions \cite{Peres1979}.
Figure~\ref{fig_Peres} shows the cycle-resolved Peres deviation for all three output ports. 
The measured Peres deviations across all output ports remain well below the $1.5\%$ level, with the largest 
absolute deviation obtained at port C, $\langle F-1 \rangle_{\mathrm{C}} = -1.39(1) \times 10^{-2}$.
This represents an approximately threefold reduction in the magnitude of the measured deviation from the quantum-mechanical prediction compared with the previous state-of-the-art classical-light interferometric implementation of the Peres test \cite{Gstir2021}.
The measured values exhibit statistically significant deviations from the complex-quantum-mechanical prediction. Thermal crosstalk between shutters accounts for a substantial part of these deviations, reproducing both their sign and approximate magnitude. A further contribution may arise from residual light propagating through nominally blocked paths due to finite shutter extinction. Importantly, the interplay between these two effects may give rise to additional systematic biases beyond their individual contributions. These effects and their combined influence are analysed in detail in Section~\ref{Experimental Systematics}.
\subsection{Sorkin test}
\begin{figure}[!t]
    \centering
    \includegraphics[width=1\linewidth]{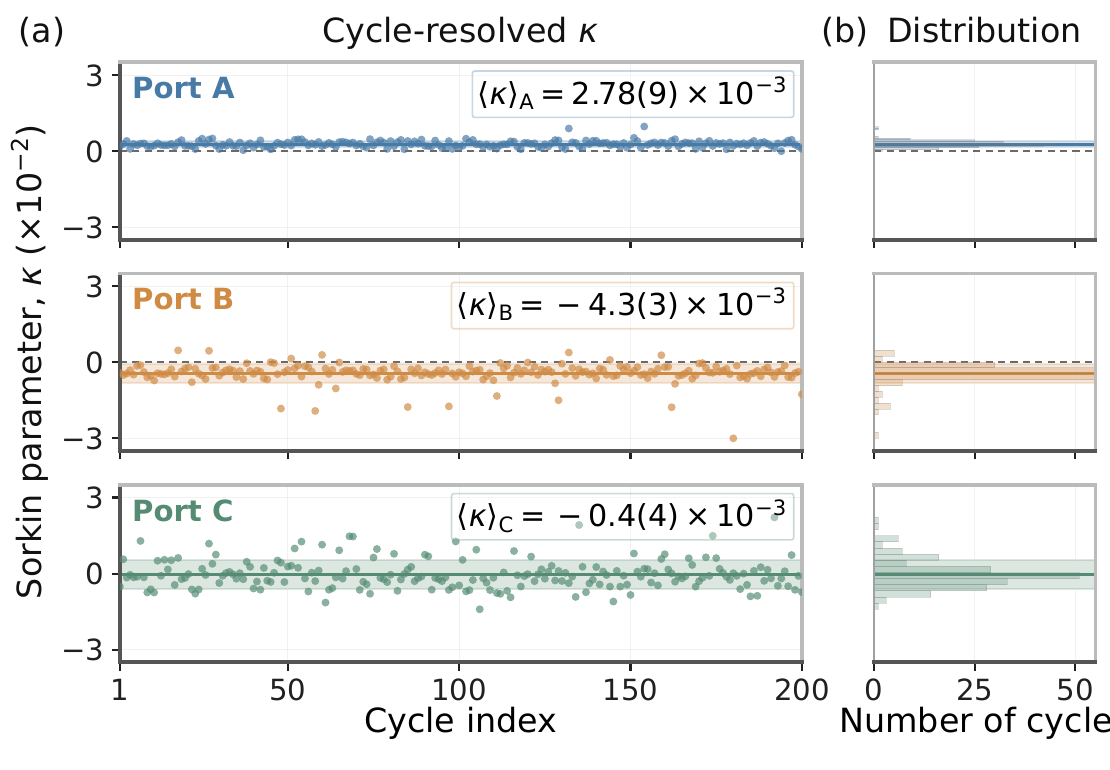}
\caption{\textbf{Cycle-resolved Sorkin test (raw results).}
Cycle-by-cycle values of the Sorkin parameter $\kappa$ for outputs A--C, with the corresponding distributions shown on the right. Solid lines indicate the cycle mean, shaded bands one standard deviation, and dashed lines the reference value $\kappa=0$.}
    \label{fig_Sorkin}
\end{figure}

The Sorkin parameter \(\kappa\) quantifies genuine third-order interference and is evaluated from all eight shutter configurations of the three-path interferometer, including the single-path, two-path, all-open ($R_{\mathrm{ABC}}$), and all-closed measurements ($R_0$). The latter is measured to remove the bias from background light and/or detector dark counts in the experiment. The parameter $\kappa$ \cite{Sinha2010} is defined as
\begin{equation}
    \kappa = \frac{\epsilon}{\delta},
\end{equation}
where $\epsilon$ is the third-order interference term
\begin{equation}
    \epsilon = R_{\mathrm{ABC}} + R_{\mathrm{A}} + R_{\mathrm{B}}
    + R_{\mathrm{C}} - R_{\mathrm{AB}} - R_{\mathrm{AC}}
    - R_{\mathrm{BC}} - R_{0},
    \label{eq:SorkinEpsilon}
\end{equation}
and $\delta$ is the sum of the second-order interference terms
\begin{equation}
\begin{aligned}
\delta &= \left|R_{\mathrm{AB}}-R_{\mathrm{A}}-R_{\mathrm{B}}+R_{0}\right|
       + \left|R_{\mathrm{AC}}-R_{\mathrm{A}}-R_{\mathrm{C}}+R_{0}\right| \\
       &\quad + \left|R_{\mathrm{BC}}-R_{\mathrm{B}}-R_{\mathrm{C}}+R_{0}\right|.
\end{aligned}
\end{equation}
According to Born's rule, standard quantum mechanics predicts $\kappa=0$, while a nonzero value would indicate higher-order interference \cite{Sorkin1994,Sinha2010}.
Figure~\ref{fig_Sorkin} shows the cycle-resolved Sorkin parameter $\kappa$ for all three output ports. 
The measured Sorkin parameters are predominantly at the \(10^{-3}\) level, with the largest absolute deviation obtained at port B, $\langle\kappa\rangle_{\mathrm{B}}=-4.3(3)\times10^{-3}$.
The observed deviations remain approximately one order of magnitude larger than those obtained in the state-of-the-art free-space single-photon experiment \cite{Vogl2021}.
We found thermal-crosstalk biases comparable in magnitude to the measured Sorkin deviations at ports A and B, although the predicted bias agrees in sign only at port B. For port C, the predicted bias is larger in magnitude than the measured deviation. This suggests that additional systematic effects contribute to the discrepancies, as discussed in Section~\ref{Experimental Systematics}.
\section{Experimental Systematics} \label{Experimental Systematics}
To assess the robustness of the measured Peres and Sorkin parameters, we consider the main experimental effects that can influence the measurement. These include 
detector nonlinearity, thermal crosstalk, and residual light due to finite shutter extinction. Depending on the effect, we either mitigate its influence through the acquisition protocol or quantify the corresponding bias in the extracted values of \(F\) and \(\kappa\).

\subsection{Detector nonlinearity}
\label{sec:detector_main}
Photon-counting detectors can exhibit rate-dependent nonlinearities,
which may introduce systematic errors when different measurement
configurations produce different count rates
\cite{Kauten2014,Kauten2017,Vogl2021,Hlousek2023,Mark2024}.
SNSPDs in particular show sublinear and supralinear responses arising from
the competing mechanisms of dead time and multi-photon absorption
\cite{Hlousek2023,Mark2024}.
We have independently characterized every SNSPD channel to which the output
ports of the chip are connected, using an incoherent two-beam
superposition measurement \cite{Kauten2014,Mark2024}. This measurement is
then used to determine an empirical rate-dependent correction for each
detector, which is applied to the data resulting from each shutter configuration and measurement
cycle before recalculating the $F$ and $\kappa$ parameters.
The details of this correction can be found in
Appendix~\ref{App:detector_nonlinearity}. The resulting systematic
contributions are summarized in Table~\ref{tab:systematic_summary} and are
at the $10^{-4}$--$10^{-3}$ level for both the $F$ and $\kappa$ parameters,
with the largest bias magnitude for both parameters observed for output B.
Detector nonlinearity constitutes a relatively small contribution compared to thermal crosstalk for both the Peres and Sorkin parameters.
\subsection{Thermal crosstalk}
\label{sec:thermal_main}
Thermal crosstalk is a common limitation in integrated circuits using TOPSs \cite{Jacques2019, Milanizadeh2019}. To compare different subsets of paths in the same interferometer, we change only the control voltages of the shutters and keep all other TOPS voltages fixed. When the shutter state is changed in our experiment, this creates a temperature gradient which induces unintended phase shifts in neighboring waveguides, leading to imperfect open  or closed  states of the corresponding shutters and resulting in a bias in the $F$ and $\kappa$ parameters. In our circuit design, we incorporated spatial separation of the waveguides and trenches with the aim of mitigating this effect, as shown in Fig.~\ref{fig_1}(b) and (c), yet thermal crosstalk remains, and heat mostly propagates through the silicon substrate. We quantified this effect through the crosstalk matrix $C_{XY}$, with $X,Y\in\{\mathrm{A},\mathrm{B},\mathrm{C}\}$. The element $C_{XY}$ denotes the signed phase shift induced in
shutter $X$ when shutter $Y$ is switched from closed to open. Experimentally, we determined $C_{XY}$ from the displacement of the voltage scan of shutter $X$ between the two states of shutter $Y$, and converted this displacement into a phase shift using the calibration of the thermo-optic phase shifters (see Appendix~\ref{App:thermal}). For the three shutters A--C, the six 
off-diagonal matrix elements fully characterize the crosstalk.

\begin{figure}[!t]
    \centering
    \includegraphics[width=\linewidth]{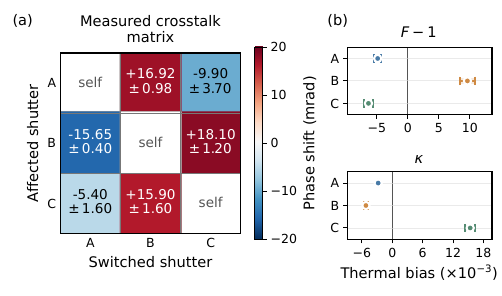}
    \caption{\textbf{Thermal crosstalk characterization and propagated bias.}
    (a) Measured shutter-to-shutter thermal crosstalk matrix, with each
off-diagonal element giving the phase shift induced in one shutter
when the other shutter is switched from its closed to its open state.
(b) Propagated crosstalk-induced biases for outputs A--C
in the Peres parameter $F-1$ (top) and the Sorkin parameter
$\kappa$ (bottom). Error bars are propagated from the
measured crosstalk-matrix uncertainties.}
    \label{fig:placeholder_thermal}
\end{figure}

Figure~\ref{fig:placeholder_thermal}(a) shows these matrix elements in
milliradians. As expected from the device geometry
seen in Fig.~\ref{fig_1}(b) and (c), the nearest-neighbor crosstalks (between A and B as well as B and C) are larger than the next-nearest-neighbor contribution between A and C.
Figure~\ref{fig:placeholder_thermal}(b)
shows the calculated biases obtained from a thermal crosstalk model of our waveguide circuit
(see the detailed treatment in Appendix~\ref{App:thermal}).
We see that the obtained biases for the Peres parameter have the same signs and comparable orders of magnitude as the raw measurements ($10^{-3}$ to $10^{-2}$) for all ports (see Table~\ref{tab:systematic_summary}), even though they do not fully explain the measured deviations. For the Sorkin parameter, the bias agrees in sign with the raw measurement only at port B and is comparable in magnitude at ports A and B, but exceeds the measured deviation in magnitude at port C. We discuss this alongside the other systematic effects in Section~\ref{sec:systematics_summary}.

\subsection{Residual light from finite shutter contrast}
\label{sec:residual_light}
Because the extinction ratios of the shutters
are finite, some residual light passes through the shutter in its closed state.
We describe this by the closed-state transmissivity $\tau_X$ of shutter $X \in \{\mathrm{A}, \, \mathrm{B}, \, \mathrm{C}\}$, defined as the power transmitted in the closed state divided by the power transmitted in the open state. The measured values are $\tau_{\mathrm{A}}=1.09\times10^{-3}$, $\tau_{\mathrm{B}}=5.77\times10^{-4}$, and $\tau_{\mathrm{C}}=6.00\times10^{-4}$, corresponding to extinction ratios of $29.6\,\mathrm{dB}$, $32.4\,\mathrm{dB}$, and $32.2\,\mathrm{dB}$. 
Although these transmissivities are small, the residual light is coherent with the light in the open paths and thus interferes with it.

With $s$ denoting the configuration of open and closed paths, the normalized field contribution from path $X$ at output port $j$ is 
\begin{equation}
  E_X^{(s,j)} =
  \begin{cases}
    E^{j}_{X,0}\,e^{i\phi_X}, & X \text{ open},\\[2pt]
    \sqrt{\tau_X}\,E^{j}_{X,0}\,e^{i(\phi_X+\phi_{\mathrm{Sh},X})}, & X \text{ closed},
  \end{cases}
  \label{eq:main_field}
\end{equation}
where $E^{j}_{X,0}$ and $\phi_X$ are the normalized amplitude and phase of the open-state field of path $X$ at that port, and $\phi_{\mathrm{Sh},X}$ is the phase of the residual field relative to the field of the same path when its shutter is open.
The amplitudes are estimated from the measured coincidence counts as $E^{j}_{X,0}=\sqrt{t_X^{(j)}}$, where $t_X^{(j)}=(R_X^{(j)}-R_0^{(j)})/N_j$ is the normalized weight of the contribution from path $X$ to output port $j$, with $N_j=\sum_{Y=\mathrm{A,B,C}}(R_Y^{(j)}-R_0^{(j)})$. Here, $R_X^{(j)}$ and $R_0^{(j)}$ are the measured coincidence counts with only path $X$ open and all paths closed, respectively. The expected coincidence counts at output port $j$ are given by $N_j|E^{(s,j)}_{\mathrm A}+E^{(s,j)}_{\mathrm B}+E^{(s,j)}_{\mathrm C}|^2$, plus a constant background, and expanding the squared modulus gives only single-path and two-path terms.
Within this model, which considers residual light as an isolated systematic effect in the absence of other imperfections such as thermal crosstalk, the alternating signs of the various terms in Eq.~\eqref{eq:SorkinEpsilon} cancel the contributions of residual light to the Sorkin parameter $\kappa$, while the presence of both effects could modify this cancelation (see Section~\ref{sec:systematics_summary}).
In the Peres test, however, each term in Eq.~\eqref{eq:peres_cosine} assumes that all detected light comes from open paths.
With residual light, the single-path-open counts $R_X^{(j)}$
also contain interference between path $X$ and the
residual fields of the two closed paths, and similarly
for the two-paths-open counts $R_{XY}^{(j)}$.
The resulting additional interference terms are proportional
to $\sqrt{\tau_X}$, with values and signs determined by the
residual phases $\phi_{\mathrm{Sh},X}$.
\begin{figure}[htbp]
    \centering
    \includegraphics[width=\linewidth]{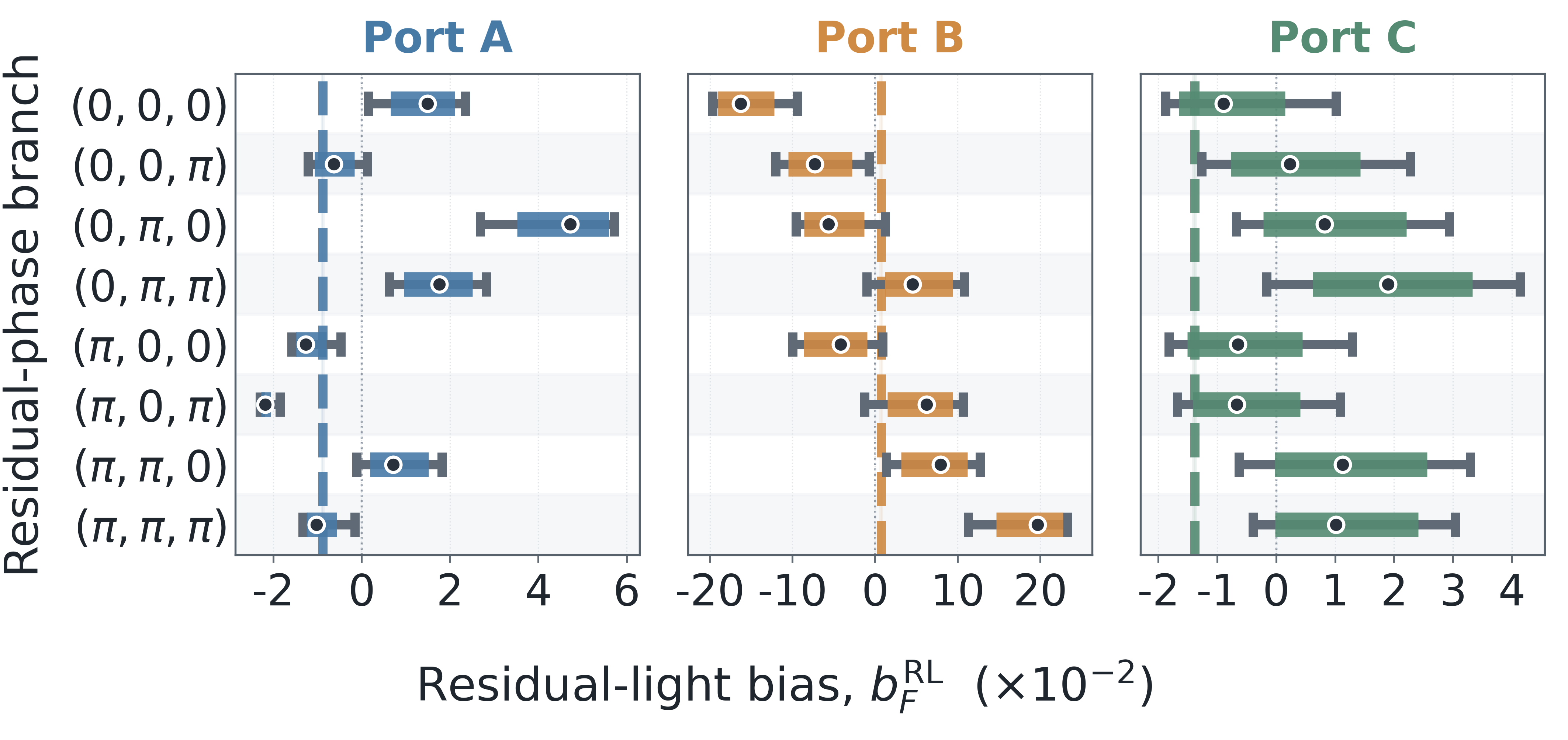}
    \caption{\textbf{Residual-light contribution to the Peres measurement.}
    Bias $b_F^{\mathrm{RL}}$ for output ports A--C, with each residual-light phase $\phi_{\mathrm{Sh},X}$ set to $0$ or $\pi$ (eight combinations) and varied by up to $\pm0.20\pi$ around that value.
    Grey lines with end caps: full range.
    Thick colored lines: range containing the central 90\% of the scanned values (5th to 95th percentile).
    Black dots: medians.
    These are summaries of a deterministic scan, not confidence intervals.
    Dashed lines: measured uncorrected deviation $F_{\mathrm{meas}}-1$. Horizontal axes in units of $10^{-2}$.}
    \label{fig:residual_light}
\end{figure}

The magnitudes of the residual fields are fixed by the measured $\tau_X$, but their phases are not known.
We attempted to measure $\phi_{\mathrm{Sh},X}$ directly and interferometrically for each shutter; however, several factors prevent a sufficiently robust phase estimate: the closed-state field is very weak, closing a shutter changes both the amplitude and the phase of its field, and the surrounding circuit (including thermal crosstalk) adds phase shifts of its own.
We therefore estimate the residual phases from a model of a single shutter (Appendix~\ref{App:residual_light}).
For an imperfect shutter tuned to its transmission minimum, the model
gives residual fields approximately in phase ($\phi_{\mathrm{Sh},X}\approx0$)
or in antiphase ($\phi_{\mathrm{Sh},X}\approx\pi$) with the open-state field, depending on the unknown combination of imperfections in the shutter.
Because we cannot measure the exact phases, we consider all eight
combinations of the $0$ and $\pi$ phase branches for the three shutters.
Since the shutter model does not capture all possible imperfections,
we allow each residual phase to deviate by up to $\pm0.20\pi$ from these values.

For each of the eight combinations of in-phase and antiphase residual fields for the three shutters, and for deviations within $\pm0.20\pi$, we calculate the counts for all eight shutter configurations with Eq.~\eqref{eq:main_field} and evaluate $F$ with the same estimator as for the data.
The transmissivities and normalized single-path contributions are held at their measured values, and the interferometer phases are reconstructed from the data as described in Appendix~\ref{App:residual_light}.
Without residual light, the model gives exactly $F=1$, so the residual-light bias is $b_F^{\mathrm{RL}}=F_{\mathrm{RL}}-1$.
Since the residual phases may also be influenced by effects beyond the scope of the model, the chosen interval of phase variation is an estimate rather than an uncertainty.
Therefore, the spread of $b_F^{\mathrm{RL}}$ over the scan is a sensitivity range, not a statistical uncertainty, and provides the order of magnitude of the bias, but does not allow correcting $F$.

Figure~\ref{fig:residual_light} shows the predicted bias.
For ports A and C, $|b_F^{\mathrm{RL}}|$ is of order $10^{-2}$, and this order of magnitude is comparable to the magnitude of the measured deviations of $F$ from 1 although the sign of the bias is altered for different phase branches. For port B, the bias reaches the order of $10^{-1}$ for some combinations of residual phases. This port is more sensitive in our model when using the measured interferometer phases (see Appendix~\ref{App:thermal}) and single-path contributions.

\subsection{Summary of systematic contributions}
\label{sec:systematics_summary}
The systematic error analysis provided us with some insight into the observed deviations for the Peres and Sorkin parameters. All biases, together with the raw measurement results, can be seen in Table~\ref{tab:systematic_summary}.

We observed that detector nonlinearity produces biases of the order of $10^{-4}$--$10^{-3}$ for both parameters, which makes its contribution comparatively small relative to thermal crosstalk for both parameters, but non-negligible relative to the measured Sorkin deviations.

We found that the thermal crosstalk biases for the Peres parameter are of the order of $10^{-3}$--$10^{-2}$, and their signs agree with the measured deviations at each port, making thermal crosstalk the primary candidate for explaining the Peres deviations, although it does not explain them fully. For the Sorkin parameter, the thermal crosstalk model produces biases of the order of $10^{-3}$--$10^{-2}$, with sign agreement only at port $\mathrm{B}$. The predicted biases are comparable in magnitude to the measured deviations at ports $\mathrm{A}$ and $\mathrm{B}$, but substantially larger at port $\mathrm{C}$.

This directly connects to the residual-light bias estimates. Our model mathematically produces biases only for the Peres parameter, and, given the many unknowns, such as shutter imperfections leading to unknown phase branches, we can report only order-of-magnitude estimates for this effect, ranging from $10^{-2}$ to $10^{-1}$. This effect could explain the additional deviation in the Peres parameter, although it does not provide a definite bias value.

In the analysis above we have treated thermal crosstalk and residual light as independent errors. However, these effects are also interlinked, considering that thermal crosstalk affects the closed-shutter phases and phase branches, and shutter imperfections also play a role in the thermal crosstalk model. The remaining discrepancies in both experiments might therefore arise partly from the combined influence of these systematic effects.

\begin{table}[!t]
    \centering
    \caption{\textbf{Measured results and systematic contributions.}
    The measured results list the values shown in
    Figs.~\ref{fig_Peres} and~\ref{fig_Sorkin}, while the
    systematic contributions summarize the bias estimates
    obtained using the approaches explained in
    Sections~\ref{sec:detector_main}, \ref{sec:thermal_main},
    and~\ref{sec:residual_light}, and in more detail in
    Appendices~\ref{App:detector_nonlinearity},
    \ref{App:thermal}, and~\ref{App:residual_light}.
    Here, $b_F$ and $b_{\kappa}$ denote the Peres and Sorkin
    biases for ports A--C, with propagated uncertainties.
    Residual-light entries denote the characteristic
    phase-dependent model sensitivity.}
    \label{tab:systematic_summary}

    \small
    \renewcommand{\arraystretch}{1.12}
    \setlength{\tabcolsep}{4pt}

    \setlength{\heavyrulewidth}{0.7pt}
    \setlength{\lightrulewidth}{0.4pt}
    \setlength{\aboverulesep}{3pt}
    \setlength{\belowrulesep}{3pt}

    \begin{tabular*}{\columnwidth}
        {@{\extracolsep{\fill}}lcc@{}}

        \toprule
        \multicolumn{3}{c}{\textbf{Measured results}} \\
        \midrule

        Port & $F-1$ & $\kappa$ \\
        \addlinespace[3pt]

        A & $(-8.76\pm0.09)\times10^{-3}$
          & $(+2.78\pm0.09)\times10^{-3}$ \\

        B & $(+7.6\pm0.7)\times10^{-3}$
          & $(-4.3\pm0.3)\times10^{-3}$ \\

        C & $(-13.9\pm0.1)\times10^{-3}$
          & $(-0.4\pm0.4)\times10^{-3}$ \\

        \addlinespace[4pt]
        \midrule
        \multicolumn{3}{c}{\textbf{Systematic contributions}} \\
        \midrule

        Port & $b_F$ & $b_{\kappa}$ \\
        \addlinespace[4pt]

        \multicolumn{3}{@{}l}{\textit{Detector nonlinearity}} \\[2pt]

        A & $(+0.34\pm0.01)\times10^{-3}$
          & $(+0.47\pm0.01)\times10^{-3}$ \\

        B & $(-1.28\pm0.04)\times10^{-3}$
          & $(-0.72\pm0.02)\times10^{-3}$ \\

        C & $(-0.20\pm0.01)\times10^{-3}$
          & $(+0.49\pm0.01)\times10^{-3}$ \\

        \addlinespace[5pt]
        \multicolumn{3}{@{}l}{\textit{Thermal crosstalk}} \\[2pt]

        A & $(-4.9\pm0.5)\times10^{-3}$
          & $(-2.79\pm0.18)\times10^{-3}$ \\

        B & $(+9.6\pm1.2)\times10^{-3}$
          & $(-5.2\pm0.3)\times10^{-3}$ \\

        C & $(-6.4\pm0.7)\times10^{-3}$
          & $(+15.4\pm1.0)\times10^{-3}$ \\

        \addlinespace[5pt]
        \multicolumn{3}{@{}l}{\textit{Residual-light sensitivity}} \\[2pt]

        A & $\mathcal{O}(10^{-2})$ & unaffected \\
        B & $\mathcal{O}(10^{-1})$ & unaffected \\
        C & $\mathcal{O}(10^{-2})$ & unaffected \\

        \bottomrule
    \end{tabular*}
\end{table}
\FloatBarrier
\section{Conclusion}
We report the first single-photon interferometric realization of the three-path Peres test, performed alongside a Sorkin test within the same fully integrated photonic platform.
We designed a custom integrated photonic chip that combines independent control of all three paths with device-level measures aimed at reducing systematic errors.
The achieved precision establishes a new experimental benchmark for tests of the complex-number structure of quantum theory.
Moreover, we performed a comprehensive analysis of experimental imperfections and quantified their contributions to the observed deviations in both tests.
The resulting systematic error analysis helps to explain the observed deviations and provides a quantitative roadmap for future experiments.
Using state-of-the-art MZI extinction ratios of $50\text{--}60\,\mathrm{dB}$ \cite{Miller2015,Wilkes2016}, together with improved suppression of thermal crosstalk \cite{Jacques2019,Milanizadeh2019}, the model predicts an approximately one-order-of-magnitude improvement in sensitivity, reaching $10^{-3}$ for the Peres test and $10^{-4}$ for the Sorkin test.
Recent work has generalized the Sorkin and Peres frameworks to multiple paths and particles, enabling tests of fifth-order interference \cite{Pleinert2021} and providing access to higher-dimensional alternatives to the complex-number structure of quantum mechanics, even beyond quaternions \cite{Saruhan2025}. Integrated photonic platforms can facilitate these experiments by allowing independent control of multiple paths and their relative phases on a single chip.
Complementary approaches involving promising alternative interference scenarios have also been proposed, using photon scattering from arrays of two-level systems \cite{Cotter2019} or the intrinsically phase-stable energy-domain interference of photoelectrons generated by attosecond photoionization of helium \cite{Foerderer2025}. Together, these developments highlight the potential of multi-constituent interference as a versatile tool for probing the mathematical foundations of quantum mechanics across a variety of physical systems. 

\section*{Acknowledgments}
The authors acknowledge Fulvio Flamini and Lukas Fiderer for fruitful discussions on the cross-talk characterisation and LioniX International for guidance in the design and the fabrication of the waveguide interferometer. The authors also thank Michal Neset for assistance with the experimental setup. This research was funded in part by the Austrian Science Fund (FWF), Projects 10.55776/PIN9593224, 10.55776/COE1, 10.55776/F71, 10.55776/P30459 and 10.55776/I2562.  

\section*{Data availability}
{The data that support the findings presented in this paper are publicly available in Ref.~\cite{data}.}

\FloatBarrier
\appendix
\makeatletter
\renewcommand{\@seccntformat}[1]{Appendix~\csname the#1\endcsname:\quad}
\makeatother
\numberwithin{equation}{section}
\renewcommand{\theequation}{\thesection\arabic{equation}}
\section{Evaluation of the Sorkin and Peres parameters}
\label{App:estimators}
The Peres and Sorkin parameters were evaluated independently for each
measurement cycle. For a given output port and shutter configuration $s$, $R_s$ denotes
the number of coincidences between heralding photons and photons
transmitted through the interferometer, after subtraction of delayed
accidental coincidences. Because every
configuration was recorded for the same number of heralding events
($1.5\times10^{7}$), the coincidence signals of different shutter
configurations can be compared directly, without further normalization.

Within each cycle, the eight shutter configurations were regrouped
according to their physical states and used to evaluate $F$ and
$\kappa$ according to Eqs.~(1)--(5).
For the Sorkin parameter, the third-order interference term $\epsilon$
and the normalization $\delta$ were evaluated independently for each
cycle, and the reported mean parameter was obtained as
$\langle\kappa\rangle=\langle\epsilon\rangle/\langle\delta\rangle$.
The cycle-resolved Sorkin values shown in Fig.~3 were calculated
using the common normalization $\langle\delta\rangle$.
Evaluating cycle by cycle 
removes the correlations between fluctuations in the unnormalised Sorkin parameter $\epsilon$ and the interference contrast $\delta$ 
and limits the influence of slow drifts \cite{Kauten2017}.

For each output port, the reported Peres parameter is the arithmetic
mean of the 200 cycle-resolved values, while the reported Sorkin
parameter is obtained from the ratio of the corresponding cycle-averaged
interference terms. Their statistical uncertainties are
given by the standard error of the mean corrected for autocorrelation,
$\sigma_{\bar{x}} = \sigma_x/\sqrt{N_{\mathrm{eff}}}$, where
$x\in\{F-1,\kappa\}$, $\sigma_x$ is the standard deviation of
the corresponding cycle-resolved distribution, and $N_{\mathrm{eff}}$
is the effective number of independent cycles inferred from the
autocorrelation of the cycle-resolved data \cite{Swanson2010}.
\section{Detector-nonlinearity characterization}
\label{App:detector_nonlinearity}

The response of each output SNSPD was characterized independently using
an incoherent two-beam superposition measurement
\cite{Kauten2014,Hlousek2023,Mark2024}. This measurement employs a free-space setup in
which a beam splitter splits the 
light beam into two parts, each of which
has an individual shutter for switching the path on and off. The path
difference between the two arms of the interferometer is kept longer than
the coherence length of the light field so that they do not interfere.
After the two arms are combined, they are sent together to the SNSPD
channel that is being characterized. Four configurations, denoted by the
binary combinations ``00'', ``01'', ``10'', and ``11'', correspond to the
dark counts, the two individual arms while the other shutter is closed,
and both arms open, respectively. After subtracting the background signal
from all measured count rates , the superposition
residuum is defined as
\begin{equation}
    \Delta
    =
    \frac{r'_{01}+r'_{10}}{r'_{11}}-1 .
    \label{eq:detector_nl_residual}
\end{equation}
Since a perfectly linear detector should give the same response to ``11''
as to the sum of ``01'' and ``10'', this quantity allows us to evaluate
the nonlinear character of the detector and to derive a rate-dependent
correction for its measured count rates.

The detector response is described empirically by an inverse transfer
function
\begin{equation}
    g(r')
    =
    r'
    +
    \sum_{m=2}^{n}
    a_m r'^{\,m},
    \label{eq:detector_inverse_response}
\end{equation}
where $r'$ is the background-subtracted count rate, $n$ is the order of
the response fit, and $a_m$ are the fit coefficients. The corrected count
rate $g(r')$ is proportional to the incident photon flux. A second-order
response is used for all detectors, since higher orders do not give a
significant improvement. The coefficients $a_m$ are obtained by mapping
the measured data to corrected rates, for which the corresponding
residuum can be written as
$\Delta_{\mathrm{corr}} = [g(r'_{01})+g(r'_{10})]/g(r'_{11}) - 1$.
Fitting the coefficients therefore corresponds to minimizing the
deviation of $\Delta_{\mathrm{corr}}$ from zero over the calibration
range, which is equivalent to restoring linearity,
$g(r'_{01})+g(r'_{10}) \simeq g(r'_{11})$.

Once the inverse function $g$ has been determined, it defines a
rate-dependent multiplicative correction factor applied to the
experimental data,
\begin{equation}
    Q\!\left(r_s^{(k)}\right)
    =
    \frac{g\!\left(r_s^{(k)}\right)}{r_s^{(k)}},
    \label{eq:detector_correction_factor}
\end{equation}
where $r_s^{(k)}$ is the background-subtracted singles rate obtained
for each acquisition cycle $k$ and shutter configuration $s$, whose
maximum lies within the calibration range. Assuming
that the same rate-dependent detection efficiency applies to the heralded
coincidence signal, the corrected coincidence value is obtained as
\begin{equation}
    R_{s,\mathrm{NLcorr}}^{(k)}
    =
    Q\!\left(r_s^{(k)}\right) R_s^{(k)},
    \label{eq:detector_coincidence_correction}
\end{equation}
where $R_s^{(k)}$ is the heralded coincidence signal defined in the main
text and in Appendix~\ref{App:estimators}, here indexed by cycle $k$.
The correction is applied independently to all three output detectors,
each acquisition cycle and shutter configuration before recalculating
$\kappa$ and $F$. The bias term is defined as
\begin{equation}
    b_x^{\mathrm{NL}}
    =
    x_{\mathrm{raw}}
    -
    x_{\mathrm{NLcorr}},
    \qquad
    x\in\{\kappa,F\}.
    \label{eq:detector_nl_bias}
\end{equation}
The resulting values are summarized in Table~\ref{tab:systematic_summary}.
The uncertainty in $b_x^{\mathrm{NL}}$ includes the paired-bootstrap
uncertainty of the raw-to-corrected difference and the uncertainty of the
fitted detector-response model.

\section{Thermal crosstalk characterization}
\label{App:thermal}
The crosstalk coefficient $C_{XY}$ is obtained from the
displacement of the transmission minimum of shutter $X$
when shutter $Y$ is switched between its closed and open
states. Using the calibrated voltage--phase relation of the
central phase shifter,
$\varphi_X(U_X)=\Delta\varphi_{0,X}
+\pi(U_X/U_{\pi,X})^2$,
the corresponding phase shift is
\begin{equation}
C_{XY}
=
\frac{\pi}{U_{\pi,X}^{2}}
\left[
\left(U_{X,\mathrm{min}}^{(Y=\mathrm{Cl})}\right)^2
-
\left(U_{X,\mathrm{min}}^{(Y=\mathrm{Op})}\right)^2
\right],
\label{eq:crosstalk_coefficient}
\end{equation}
where $U_{X,\mathrm{min}}^{(Y=\mathrm{Cl})}$ and
$U_{X,\mathrm{min}}^{(Y=\mathrm{Op})}$ are the voltages corresponding
to the transmission minima with shutter $Y$ closed
and open, respectively, and $U_{\pi,X}$ is the voltage
required for a phase shift of $\pi$.

\begin{figure}[htbp]
    \centering
    \includegraphics[width=1\linewidth]{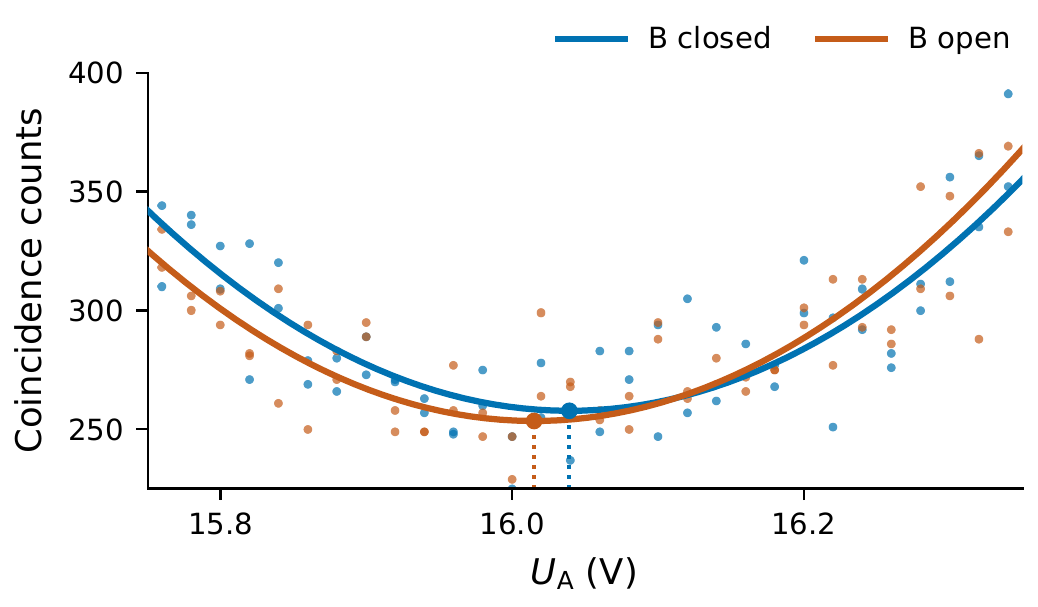}
    \caption{Representative thermal-crosstalk measurement.
    Measured coincidence counts as a function of the voltage
    applied to shutter A, with neighboring shutter B in its
    closed and open states. The solid curves represent
    quadratic fits to the measured data, while the dots and
    vertical dotted lines indicate the corresponding
    transmission minima.
    }
    \label{fig:crosstalk_voltage_scan}
\end{figure}

A representative voltage scan illustrating the displacement of the
transmission minimum due to thermal crosstalk is shown in
Fig.~\ref{fig:crosstalk_voltage_scan}. Repeating this procedure for
all ordered shutter pairs yields the six off-diagonal crosstalk
coefficients shown in Fig.~\ref{fig:placeholder_thermal}(a).
To account for the different heater positions in the
shutters, we introduce the signed differential-phase
coefficients $a_{XY}$, related to the measured crosstalk
coefficients by $a_{\mathrm{A}Y}=C_{\mathrm{A}Y}$,
$a_{\mathrm{B}Y}=-C_{\mathrm{B}Y}$, and
$a_{\mathrm{C}Y}=-C_{\mathrm{C}Y}$, with $Y\neq X\in \{\mathrm{A}, \, \mathrm{B}, \, \mathrm{C}\}$.
The signs follow from the heater geometry shown in
Fig.~\ref{fig_1}(b), using the upper-minus-lower
arm convention for the differential phases.
To formulate our thermal crosstalk model, we denote the
states of the three shutters in configuration $s$ by
$q_{\mathrm{A}},q_{\mathrm{B}},q_{\mathrm{C}}\in\{0,1\}$,
where $0$ and $1$ correspond to the closed and open
states, respectively. We denote the upper-minus-lower arm phase difference of shutter $X$, measured relative to its nominal closed-state value, by $\delta\varphi_X$ and define it as
\begin{equation}
\begin{aligned}
\delta\varphi_{\mathrm{A}} &=
\pi q_{\mathrm{A}}
+ a_{\mathrm{AB}}q_{\mathrm{B}}
+ a_{\mathrm{AC}}q_{\mathrm{C}},\\
\delta\varphi_{\mathrm{B}} &=
\pi q_{\mathrm{B}}
+ a_{\mathrm{BA}}q_{\mathrm{A}}
+ a_{\mathrm{BC}}q_{\mathrm{C}},\\
\delta\varphi_{\mathrm{C}} &=
-\pi q_{\mathrm{C}}
+ a_{\mathrm{CA}}q_{\mathrm{A}}
+ a_{\mathrm{CB}}q_{\mathrm{B}}.
\end{aligned}
\label{eq:crosstalk_phases}
\end{equation}
Here, the nominal terms $\pm\pi q_X$ describe the change
in the phase difference between the two arms of each
shutter when the shutter is switched from closed to open, in the absence of thermal crosstalk. Their signs depend on the heater
positions and the direction of the voltage change. Using the differential phases in Eq.~\eqref{eq:crosstalk_phases}, the crosstalk-modified
shutter transmissions are given by
$T_X^{\mathrm{Ct}}=\sin^2(\delta\varphi_{X}/2)$,
with $X\in\{\mathrm{A},\mathrm{B},\mathrm{C}\}$,
assuming ideally calibrated MZIs with no residual light.

In order to be able to define a model and propagate the effect of the thermal crosstalk, we need to reconstruct the relative phases between the amplitudes propagating along the main interferometer branches for each output port. We define the two-path phase differences as $\Delta\phi_{\mathrm{AB}}=\phi_{\mathrm{A}}-\phi_{\mathrm{B}}$,
$\Delta\phi_{\mathrm{BC}}=\phi_{\mathrm{B}}-\phi_{\mathrm{C}}$, and
$\Delta\phi_{\mathrm{CA}}=\phi_{\mathrm{C}}-\phi_{\mathrm{A}}$, with $\phi_X$ as the phase of the amplitude propagating along path $X$. These phases 
vary for every output port, as they depend on the unitary transformation of
the output combiner. 
The cosines of these two-path phase differences can be extracted using Eq.~\eqref{eq:peres_cosine} and the measured data.
Due to the even symmetry of the cosine in Eq.~\eqref{eq:peres_cosine}, there is a sign ambiguity for each of the three phase differences.
We consider all eight sign combinations with $+$ and $-$. Each resulting phase triplet is then projected onto the closest plane satisfying $\Delta\phi_{\mathrm{AB}}+\Delta\phi_{\mathrm{BC}}+\Delta\phi_{\mathrm{CA}}=2\pi n$, where $n$ is an integer. This ensures $F=1$ if crosstalk does not exist in our model. The two candidate sign combinations with the shortest projection distance to the closure condition form a pair related by an overall sign flip, which cannot be distinguished using the cosine values alone.

For a realistic modeling of the crosstalk it is required, however, to resolve this ambiguity, as the crosstalk-induced phase shifts act in a certain direction.
To resolve between the two possible phases, we performed additional two-path measurements with scanned phase delays, 
using the same input $\mathrm{A}$ as in the main measurement. For these measurements, we used two configurations: shutters $\mathrm{A}$ and $\mathrm{B}$ open while shutter $\mathrm{C}$ is closed, or shutters $\mathrm{B}$ and $\mathrm{C}$ open while shutter $\mathrm{A}$ is closed. For both measurements, we measured all output ports while scanning one of the extra TOPSs that control individual path phases after the shutter structure containing $\mathrm{X}_1$, $\mathrm{X}$, and $\mathrm{X}_2$ and before the output combiner, as seen in Fig.~\ref{fig_1}(b) (scanned for path $\mathrm{A}$ for the former and for path $\mathrm{C}$ for the latter measurement configuration). We then determined the signs by observing whether the signal increases or decreases as the applied voltage for the scanned TOPSs increases from zero, corresponding to a shift towards more constructive or destructive interference. Together with our phase definitions and the paths being scanned, this allows us to extract information about the appropriate phase family and resolves the sign ambiguity.

We then use the selected projected phases as reference phases
$\Delta\phi_{XY}^{\mathrm{ref}}$ for the two-open
configurations $(1,1,0)$ for AB, $(0,1,1)$ for BC, and
$(1,0,1)$ for CA. Since these phases are reconstructed from
measurements that already contain thermal crosstalk, we
calculate the additional phase changes relative to the
corresponding reference configurations. Taking the geometry of the TOPSs in the shutters into account, the interferometric phase differences in the thermal-crosstalk model are therefore
\begin{subequations}\label{eq:ct_reference_phases}
\begin{align}
&\begin{aligned}
\Phi_{\mathrm{AB}}^{\mathrm{Ct}}
&= \Delta\phi_{\mathrm{AB}}^{\mathrm{ref}}
   - \frac{\pi}{2}(q_{\mathrm{A}}-q_{\mathrm{B}})
   +\chi_{\mathrm{A}}-\chi_{\mathrm{B}} \\
&\quad - \frac{1}{2}\Bigl[
   a_{\mathrm{AB}}(q_{\mathrm{B}}-1)
   +a_{\mathrm{BA}}(q_{\mathrm{A}}-1) \\
&\qquad\qquad
   +(a_{\mathrm{AC}}-a_{\mathrm{BC}})q_{\mathrm{C}}
   \Bigr],
\end{aligned}
\displaybreak[1]\\[5pt]
&\begin{aligned}
\Phi_{\mathrm{BC}}^{\mathrm{Ct}}
&= \Delta\phi_{\mathrm{BC}}^{\mathrm{ref}}
   - \frac{\pi}{2}(q_{\mathrm{B}}-q_{\mathrm{C}})
   +\chi_{\mathrm{B}}-\chi_{\mathrm{C}} \\
&\quad + \frac{1}{2}\Bigl[
   -a_{\mathrm{CB}}(q_{\mathrm{B}}-1)
   -a_{\mathrm{BC}}(q_{\mathrm{C}}-1) \\
&\qquad\qquad
   +(a_{\mathrm{BA}}-a_{\mathrm{CA}})q_{\mathrm{A}}
   \Bigr],
\end{aligned}
\displaybreak[1]\\[5pt]
&\begin{aligned}
\Phi_{\mathrm{CA}}^{\mathrm{Ct}}
&= \Delta\phi_{\mathrm{CA}}^{\mathrm{ref}}
   - \frac{\pi}{2}(q_{\mathrm{C}}-q_{\mathrm{A}})
   +\chi_{\mathrm{C}}-\chi_{\mathrm{A}} \\
&\quad + \frac{1}{2}\Bigl[
   a_{\mathrm{CA}}(q_{\mathrm{A}}-1)
   +a_{\mathrm{AC}}(q_{\mathrm{C}}-1) \\
&\qquad\qquad
   +(a_{\mathrm{CB}}+a_{\mathrm{AB}})q_{\mathrm{B}}
   \Bigr].
\end{aligned}
\end{align}
\end{subequations}

Here, the terms with $\pi/2$ follow the treatment in
Ref.~\cite{sebastian_thesis}, assigning the field transmitted
near the closed-state transmission minimum a phase of
$+\pi/2$ relative to the open state. On the other side
of the minimum, this relative phase is $-\pi/2$.
The terms $\chi_X$ account for this difference of $\pi$,
depending on the direction of the crosstalk-induced shift. Defining the
crosstalk-induced differential-phase shifts as
$d_{\mathrm{A}}=a_{\mathrm{AB}}q_{\mathrm{B}}+a_{\mathrm{AC}}q_{\mathrm{C}}$,
$d_{\mathrm{B}}=a_{\mathrm{BA}}q_{\mathrm{A}}+a_{\mathrm{BC}}q_{\mathrm{C}}$, and
$d_{\mathrm{C}}=a_{\mathrm{CA}}q_{\mathrm{A}}+a_{\mathrm{CB}}q_{\mathrm{B}}$, we set
\begin{equation}
\chi_X=
\begin{cases}
-\pi, & q_X=0,\ X=\mathrm{A},\ d_X>0,\\
-\pi, & q_X=0,\ X\in\{\mathrm{B},\mathrm{C}\},\ d_X<0,\\
0, & \text{otherwise}.
\end{cases}
\label{eq:ct_branch_selection}
\end{equation}
Using these definitions, the modeled coincidence counts at output
port $j$ are
\begin{equation}
\begin{aligned}
R_{s}^{(j),\mathrm{Ct}}
&=R_0^{(j)}+N_j\Biggl[
\sum_X t_X^{(j)}T_X^{\mathrm{Ct}}\\
&\quad+2\sum_{(X,Y)}
\sqrt{t_X^{(j)}t_Y^{(j)}
T_X^{\mathrm{Ct}}T_Y^{\mathrm{Ct}}}\,
\cos\Phi_{XY}^{(j),\mathrm{Ct}}
\Biggr].
\end{aligned}
\label{eq:ct_model_counts}
\end{equation}
Here, the normalized single-path contributions
$t_X^{(j)}$, count scale $N_j$, and background
$R_0^{(j)}$ are defined in
Section~\ref{sec:residual_light}.
The sums run over $X\in\{\mathrm{A},\mathrm{B},\mathrm{C}\}$
and $(X,Y)\in\{(\mathrm{A},\mathrm{B}),
(\mathrm{B},\mathrm{C}),(\mathrm{C},\mathrm{A})\}$,
with all transmissions and phases evaluated for the
same shutter configuration $s$.

\section{Residual light from finite shutter extinction}
\label{App:residual_light}
Using the field contributions defined in Eq.~\eqref{eq:main_field}, we calculate
the expected coincidence counts for each shutter configuration
$s$ at output port $j$ as
\begin{equation}
\label{eq:residual_model}
R_s^{(j),\mathrm{RL}}
= R_0^{(j)} +
N_j
\left|
\sum_{X\in \{\mathrm{A,B,C}\}}
E_X^{(s,j)}
\right|^2.
\end{equation}
To estimate the unknown residual phases $\phi_{\mathrm{Sh},X}$,
we model an individual shutter using a transfer-matrix approach
that accounts for imperfections in its optical components.
The shutter consists of four directional couplers and three
internal phase shifters, described by
\begin{equation}
U_{\mathrm{Sh},X}
=
U_{\mathrm{DC}}
U_{\varphi_{X2}}
U_{\mathrm{DC}}
U_{\varphi_{X}}
U_{\mathrm{DC}}
U_{\varphi_{X1}}
U_{\mathrm{DC}}.
\end{equation}

Here, $\varphi_{X1}$ and $\varphi_{X2}$ control the two MZI
beam splitters, while $\varphi_X$ controls the shutter
transmission, as illustrated in Fig.~\ref{fig_1}(b).
The directional-coupler and phase-shifter matrices are given by

\begin{equation}
U_{\mathrm{DC}} =
\begin{pmatrix}
r & it\\
it & r
\end{pmatrix},
\qquad
U_{\varphi} =
\begin{pmatrix}
e^{i\varphi} & 0\\
0 & 1
\end{pmatrix},
\end{equation}
where $r$ and $t$ are the real transmission and coupling
amplitudes, respectively, satisfying $r^2+t^2=1$.

For ideal balanced couplers ($r=t=1/\sqrt{2}$), the transmitted
field vanishes at $\varphi_{X1}=\varphi_{X2}=\pi/2$ and
$\varphi_X=\pi$, where its phase is undefined. Approaching this
point from either side gives a relative residual phase of
$\phi_{\mathrm{Sh},X}^{\mathrm{ideal}}=\pm\pi/2$,
as discussed in Ref.~\cite{sebastian_thesis}.
\begin{figure}[htbp]
    \centering
    \includegraphics[width=1\linewidth]{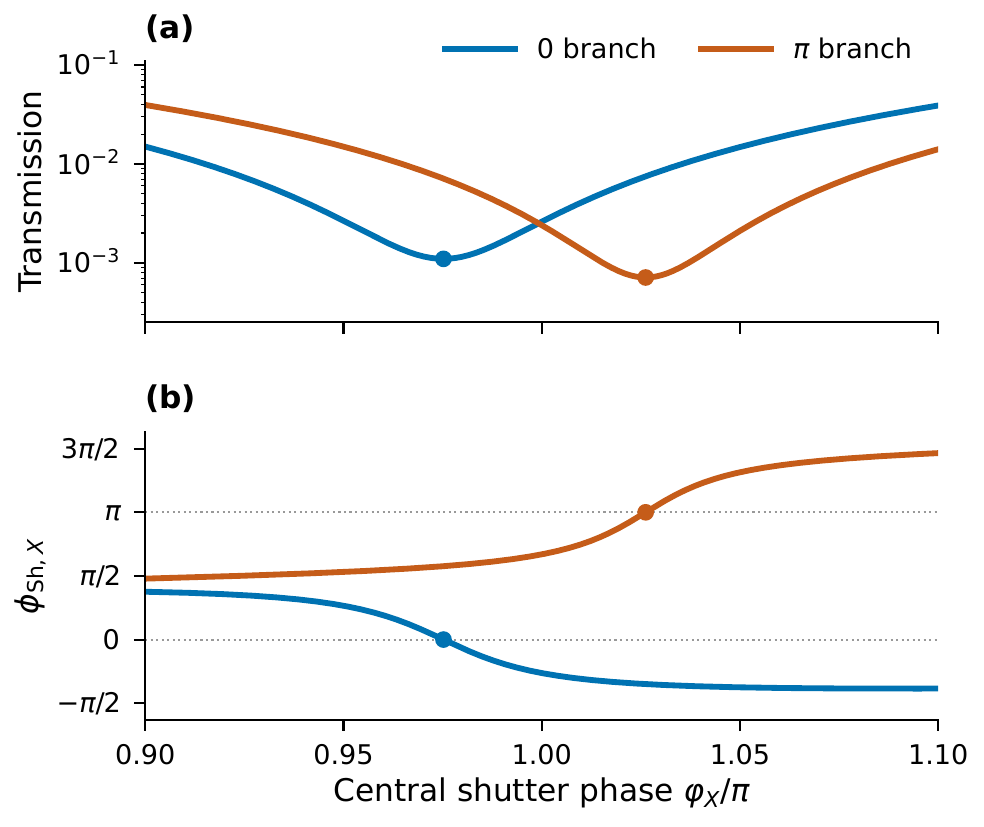}
    \caption{
    Transfer-matrix calculation of (a) normalized transmission
    and (b) relative residual-field phase $\phi_{\mathrm{Sh},X}$
    as functions of the central shutter phase $\varphi_X$.
    Two representative imperfect shutters are modeled with
    $(r^2,\varphi_{X1}/\pi,\varphi_{X2}/\pi)
    =(0.48,0.540,0.480)$ and $(0.52,0.475,0.507)$,
    corresponding to the $0$ and $\pi$ branches, respectively.
    For each example, the four directional couplers have the same
    splitting ratio, while the outer MZI phases are kept fixed
    as $\varphi_X$ is varied. The dots mark the transmission
    minima. The chosen parameters are not measured values,
    but give extinction ratios close to those obtained experimentally.
}
    \label{fig:residual_shutter_model}
\end{figure}

For an imperfect shutter, the two interfering field
contributions generally do not cancel completely. With the
outer MZI phases fixed and the open and closed states set
at the transmission maximum and minimum, respectively,
the residual field is either in phase or in antiphase with
the open-state field, giving $\phi_{\mathrm{Sh},X}\in\{0,\pi\}$
for nonzero residual transmission.
These two possible branches are independent of the particular
coupler splitting ratios or fixed internal phase settings,
although which branch occurs depends on these parameters.
This behavior is illustrated in
Fig.~\ref{fig:residual_shutter_model} for two representative
cases.

For the residual-phase sensitivity analysis described in the
main text and illustrated in Fig.~\ref{fig:residual_light}, we write
\begin{equation}
    \phi_{\mathrm{Sh},X}
    =
    \phi_{\mathrm{Sh},X}^{(0)}
    +\delta\phi_X,
    \qquad
    |\delta\phi_X|\leq 0.20\pi,
    \label{eq:residual_phase_neighborhood}
\end{equation}
where $\phi_{\mathrm{Sh},X}^{(0)}\in\{0,\pi\}$ denotes the
nominal phase branch.

For each of the eight branch combinations and each output port,
the three phase deviations are sampled at 21 equally spaced
points within the interval specified in
Eq.~\eqref{eq:residual_phase_neighborhood}, resulting in
$21^3$ different phase triplets per branch combination.
The measured transmissivities, normalized single-path
contributions, and reconstructed interferometer phases are
kept fixed. For each output port, we set $\phi_{\mathrm{A}}=0$ as the
phase reference and obtain $\phi_{\mathrm{B}}$ and $\phi_{\mathrm{C}}$ from the
reconstructed pairwise phase differences, after enforcing
the phase-closure relation as described in Appendix~\ref{App:thermal}.
For each phase triplet, the coincidence counts for all
eight shutter configurations are calculated using
Eq.~\eqref{eq:residual_model}, and $F$ is evaluated with
the same estimator as for the experimental data.

\FloatBarrier
\bibliographystyle{unsrt}
\bibliography{bibliography}

\end{document}